\RequirePackage[T1]{fontenc}
\documentclass[journal,10pt,letterpaper]{IEEEtran}
\usepackage[cmex10]{amsmath}
\usepackage{graphicx}
\usepackage{booktabs}
\usepackage{cite}
\usepackage{url}
\usepackage{tikz}
\usetikzlibrary{arrows.meta}
\graphicspath{{figures/}}
\begin{document}
%\raggedbottom
\flushbottom
\title{Dynamic Modeling of Bursty AI Training\\ Workload of Data Centers for Grid Simulations}
\author{Jiaqi~Ma,~\IEEEmembership{Graduate Student Member, IEEE,} Yuzhang~Lin,~\IEEEmembership{Senior Member, IEEE,} Jiansheng~Wang, and~Wenqi~Cui,~\IEEEmembership{Member, IEEE}
% \thanks{J. Ma, J. Wang, W. Cui and Y. Lin are with the Department of Electrical and Computer Engineering, New York University, New York, NY 11201 USA (e-mail: jm9694@nyu.edu).} %
}
\maketitle

\begin{abstract}
Bursty power consumption during AI training poses emerging challenges to grid stability. This letter develops a mechanistic dynamic model linking AI model architecture, training hyperparameters,
hardware, and parallelization strategies to IT power load trajectories through computation, communication, and resource contention. Complementing existing electrical-component-focused data center models, it is validated against real-world AI training datasets and demonstrated in electromagnetic transient (EMT) simulation.
\end{abstract}


% \section{Introduction}
% \IEEEPARstart{A}{I} training generates recurring load variations driven by periodic computation and communication phases. To accurately evaluate these impacts in electrical and power grid studies, a direct link must be established between training configurations and the resulting power levels, phase durations, and overall energy consumption.

% Existing electromagnetic transient (EMT) and stability models describe converter and power-delivery dynamics of data centers~\cite{gyang}. Workload models capture scheduling and power-state transitions~\cite{hsm}, while analytical GPU models relate kernel structure to power~\cite{energaizer}. However, cross-configuration studies also require capturing how power demand responds to changes in computational workloads and communication dependencies.

% While statistical models~\cite{hsm} treat within-job power states as empirical, these are derived here directly from the underlying work graph. By coupling resource allocation to task completion rates and unit-work energies, this letter bridges timing and energy to model work progression. Through shared-parameter configuration comparisons and a service-reclamation ablation study, we analyze 
% how these mechanisms redistribute phase timing and determine aggregate demand.

\vspace{-12pt}

\section{Introduction}
\vspace{0pt}
\IEEEPARstart{T}{he} proliferation of artificial intelligence data centers (AIDCs) poses emerging challenges to power system dynamics and stability. Large-scale AI training involves synchronized computation and communication across numerous GPUs, resulting in abrupt and large-magnitude power fluctuations and causing voltage and frequency excursions and grid oscillations. This creates an urgent need for dynamic modeling of AIDC loads for time-domain grid simulations.

Existing dynamic models of AIDCs primarily focus on power electronic interfaces and power delivery systems~\cite{gyang,ercot}. While effective in characterizing AIDC responses to grid-side disturbances, these models represent computing loads as simplified electrical equivalents or externally prescribed power profiles, without modeling the computational processes that originate load disturbances. The existing work on computational workload models either rely on empirical or statistical power consumption parameter settings that are not derived from the characteristics of the workload itself~\cite{hsm}, or only works for single-GPU workloads and cannot account for multi-GPU or multi-node coordination and aggregation~\cite{energaizer}.

To address this gap, this letter develops a mechanistic dynamic model of AI training that explicitly accounts for computation, communication, and resource contention. The model relates AI model architecture, training hyperparameters, type and number of GPUs and computing nodes, and distributed training strategies to the magnitude, duration, and recurrence of power fluctuations. Complementary to existing AIDC models focusing on electrical components, the proposed model can be integrated with them to enable time-domain grid simulations of compute-workload-induced disturbances. The model is validated against real-world AI training data and its integration with electromagnetic transient (EMT) simulation.

\vspace{-0.2cm}
\section{AI-Workload-Driven Power Demand Modeling}
A GPU comprises three shared hardware subsystems $\mathcal{K}:=\{\mathrm{SM},\mathrm{HBM},\mathrm{IO}\}$, corresponding to streaming multiprocessors (SMs), high-bandwidth memory (HBM), and I/O links. AI training tasks can utilize multiple subsystems simultaneously and is represented across four workload channels $c\in\{F,Q,M,B\}$, representing matrix computation $F$, non-matrix computation $Q$, memory access $M$, and I/O communication $B$, respectively. The key to modeling GPU dynamic power is
to characterize the time-resolved execution of these
workload channels subject to the resource constraints
imposed by $\mathcal{K}$,
and to map the resulting subsystem activity to
instantaneous power consumption.

\vspace{-0.3cm}
\subsection{Training Workload and Task Dependencies}
AI training can be decomposed into forward, backward, optimizer, and communication tasks.
% A GPU comprises three shared hardware subsystems $\mathcal{K}:=\{\mathrm{SM},\mathrm{HBM},\mathrm{IO}\}$, corresponding to streaming multiprocessors (SMs), high-bandwidth memory (HBM), and I/O links. Because a forward, backward, optimizer, or communication task can utilize multiple subsystems simultaneously, task $j$ on GPU $g$ is represented across four workload channels $c\in\{F,Q,M,B\}$, representing matrix computation $F$, non-matrix computation $Q$, memory access $M$, and I/O communication $B$, respectively.
Let $\mathbf{w}_{gj}=(w_{F,gj},w_{Q,gj},w_{M,gj},w_{B,gj})^{\mathsf T}$ denote the workload vector for GPU $g$ and task $j$, 
% Correspondingly, the workload vector for GPU $g$ and task $j$ is $\mathbf{w}_{gj}=(w_{F,gj},w_{Q,gj},w_{M,gj},w_{B,gj})^{\mathsf T}$, 
where $w_{F,gj}$ and $w_{Q,gj}$ denote the matrix floating-point operation (FLOP) count and non-matrix operation count (such as activations and normalization) executed on the SMs, while $w_{M,gj}$ and $w_{B,gj}$ denote the bytes transferred across HBM and I/O links, respectively.

The training configuration determines each $\mathbf{w}_{gj}$ and their per-update aggregates, denoted by $W$.
Consider a dense-attention transformer with $L$ layers, hidden width $H$, gated feedforward width $I$, vocabulary size $V$, and sequence length $S$. Its per-update matrix workload $W_{F,g}=\sum_j w_{F,gj}$ is~\cite{korthikanti}
\vspace{-0.2cm}
\begin{equation}
W_{F,g}=\frac{6K_\mu bS}{p}\left[L(4H^2+3HI+2SH)+HV\right],
\label{eq:budget}
\end{equation}
where $b$ is the microbatch size, $K_\mu$ is the gradient-accumulation count, $p$ is the tensor-parallel degree, and the constant factor of 6 accounts for the forward and backward passes without activation recomputation. Model sharding and adapter-based fine-tuning modify these workload quantities accordingly. Similarly, $w_{M,gj}$ and $w_{Q,gj}$ follow from the sizes and numerical precision of the tensors processed in task $j$.

Each communication task determines $w_{B,gj}$ by scaling its tensor payload with a topology and algorithm dependent traffic factor. Under tensor parallelism, each update executes $K_\mu(4L+2)$ single-precision activation all-reduces (a collective communication) of $4bSH$ bytes with traffic factor $\kappa_g^{\mathrm{AR}}$, so each task transfers $w_{B,gj}=4\kappa_g^{\mathrm{AR}}bSH$ bytes. Summing $w_{B,gj}$ over these tasks gives the per-update communication workload
\vspace{-0.3cm}
\begin{equation}
W_{B,g}=4K_\mu(4L+2)\kappa_g^{\mathrm{AR}}bSH.
\label{eq:communication-work}
\end{equation}

In execution, each task $j$ is assigned to a GPU (or GPU group), and its start time $t_j^{\mathrm{s}}$ is constrained by task readiness $t_j^{\mathrm{node}}$ and the completion times $t_i^{\mathrm{e}}$ of its predecessors $\mathrm{pred}(j)$,
\vspace{-0.3cm}
\begin{equation}
t_j^{\mathrm{s}}=
\max\left\{t_j^{\mathrm{node}},\max_{i\in\mathrm{pred}(j)}t_i^{\mathrm{e}}\right\}.
\label{eq:precedence}
\end{equation}
Here, $t_j^{\mathrm{s}}$ takes the earliest time allowed by execution order, resource availability, setup delays, and participant synchronization for collectives. Independent tasks, such as gradient communication and backward computation~\cite{megatron}, can overlap on the same GPU before downstream synchronization.

\vspace{-6pt}

\subsection{Resource-Constrained Execution Dynamics}
Task $j$ carries channel workloads $w_{c,gj}$ ($c\in\{F,Q,M,B\}$) from $\mathbf{w}_{gj}$. By default, before resource sharing or power limiting, the bottleneck channel sets its nominal progress rate $\mu_j(t)$ and channel throughputs $\gamma_{c,gj}^0(t)$:
\begin{equation}
\mu_j(t)=\min_{g\in \mathcal{G},c:\,w_{c,gj}>0}\frac{C_{c,gj}^0(t)}{w_{c,gj}},
\quad \gamma_{c,gj}^0(t)=w_{c,gj}\mu_j(t),
\label{eq:normalization}
\end{equation}
where $\mathcal{G}$ denotes the set of GPUs used to perform task $j$, $C_{c,gj}^0(t)$ is the nominal single-task capacity of $c$. When an isolated service time is specified, its reciprocal sets the nominal rate, subject to the same channel limits. Any additional setup delay enters $t_j^{\mathrm{s}}$.

Let $\mathcal{A}(t)=\{j:t_j^{\mathrm{s}}\leq t<t_j^{\mathrm{e}}\}$ be the active task set, and $\mathcal{A}_{k,g}(t)\subseteq\mathcal{A}(t)$ the subset using resource $k\in\mathcal{K}$. Contention and power limits scale task $j$'s rate by a sharing factor $\lambda_j(t)\in[0,1]$, giving channel throughputs $\gamma_{c,gj}(t)=\lambda_j(t)\gamma_{c,gj}^0(t)$. For HBM and I/O links ($c\in\{M,B\}$), total throughput satisfies
\begin{equation}
\sum_{j\in\mathcal{A}_{k,g}(t)}\gamma_{c,gj}(t)\leq [1-r_{k,g}(t)]C_{k,g}(t),
\label{eq:progress}
\end{equation}
where $C_{k,g}(t)>0$ is the resource capacity and $r_{k,g}(t)\in[0,1]$ is the reserve ratio for background runtime and control overhead. At unit sharing factor, the HBM or I/O load fraction is
$A_{k,gj}(t)=\gamma_{c,gj}^0(t)/C_{k,g}(t)$. On the SMs, channels $F$ and $Q$ share the resource with reserve ratio $r_{\mathrm{SM},g}(t)$. Under concurrent execution, other tasks can utilize a fraction $\eta\in[0,1]$ of task $j$'s spare matrix service time $h_{gj}(t)=w_{F,gj}\bigl(1/C_{F,gj}^0(t)-1/C_{A,g}\bigr)$, where $C_{A,g}$ is the peak compute capacity. With $A_{\mathrm{SM},gj}^0(t)$ denoting the SM loading at $\eta=0$,
the effective loading is
\begin{equation}
A_{\mathrm{SM},gj}(t)=A_{\mathrm{SM},gj}^0(t)-\eta\mu_j(t)h_{gj}(t).
\label{eq:reclaim}
\end{equation}

Let $x_j(t)\in[0,1]$ denote the completion progress of task $j$, and let $\boldsymbol{\lambda}(t)$ collect the active sharing factors (with collective communication tasks sharing a common $x_j$ and $\lambda_j$ across participating GPUs). The coupled execution dynamics follow
\begin{subequations}\label{eq:dynamics}
\begin{align}
&x_j(t) = \int_{t_j^{\mathrm{s}}}^{t}\lambda_j(\tau)\mu_j(\tau)\,d\tau,
\qquad t_j^{\mathrm{s}}\leq t\leq t_j^{\mathrm{e}}, \label{eq:dyn-state}\\
&\sum_{j\in\mathcal{A}_{k,g}(t)} A_{k,gj}(t)\lambda_j(t) + r_{k,g}(t) \leq 1,
\qquad \forall k\in \mathcal{K}, \label{eq:dyn-resource}\\
&P_g\bigl(t,\boldsymbol{\lambda}(t)\bigr) \leq P_{\max,g},
\qquad \forall g, \label{eq:dyn-power}
\end{align}
\end{subequations}
where $P_g\bigl(t,\boldsymbol{\lambda}(t)\bigr)$ is GPU board power and $P_{\max,g}$ is its power cap. The allocator increases the sharing factors equally until reaching a resource or power limit, then allocates the remaining capacity to unconstrained tasks. While the board power limit remains binding, power is held at $P_{\max,g}$ and the affected tasks take longer to complete. Task $j$ completes at the earliest time $t_j^{\mathrm{e}}$ where $x_j(t)=1$, conserving channel work ($\int_{t_j^{\mathrm{s}}}^{t_j^{\mathrm{e}}}\gamma_{c,gj}(\tau)\,d\tau = w_{c,gj}$) and triggering downstream tasks via~\eqref{eq:precedence}. Between task events, rates remain piecewise constant so completion times follow directly; when capacities vary, execution dynamics are solved by numerical integration.

\subsection{Power Synthesis and External Interfaces}

For each workload channel $c\in\{F,Q,M,B\}$ on GPU $g$, normalizing a state-dependent power increment $a_{c,gj}(t)$ by a fixed calibration reference throughput $C_c^{\mathrm{ref}}$ gives the specific energy $\epsilon_{c,gj}(t)=a_{c,gj}(t)/C_c^{\mathrm{ref}}$ (collected in $\boldsymbol{\epsilon}_{gj}(t)$) and dynamic power $\epsilon_{c,gj}(t)w_{c,gj}\dot{x}_j(t)$. For matrix operations, concurrent on-GPU communication indicated by $z_{gj}^{\mathrm{co}}(t)\in\{0,1\}$ scales the uncontended specific energy $\epsilon_{F,gj}^0$ by an empirical factor $\chi$:
\begin{equation}
\epsilon_{F,gj}(t)=\epsilon_{F,gj}^0\left[1+(\chi-1)z_{gj}^{\mathrm{co}}(t)\right].
\label{eq:arithmetic}
\end{equation}
Total board power $P_g\bigl(t,\boldsymbol{\lambda}(t)\bigr)$ sums idle baseline power $P_{0,g}$, dynamic work power over active tasks $\mathcal{A}_g(t)$ on GPU $g$, and control/polling support overhead $\Pi_g\bigl(t,\boldsymbol{\lambda}(t)\bigr)$:
\begin{equation}
\begin{aligned}
P_g\bigl(t,\boldsymbol{\lambda}(t)\bigr)
&=P_{0,g}+\Pi_g\bigl(t,\boldsymbol{\lambda}(t)\bigr)+\sum_{j\in\mathcal{A}_g(t)}\boldsymbol{\epsilon}_{gj}(t)^{\mathsf T}\mathbf{w}_{gj}\dot{x}_j(t)\\
&=P_g^{\mathrm{fix}}(t)+\sum_{j\in\mathcal{A}_g(t)}\beta_{gj}(t)\lambda_j(t).
\end{aligned}
\label{eq:power}
\end{equation}
% Because $\dot{x}_j(t)=\lambda_j(t)\mu_j(t)$ and support overhead is affine in $\boldsymbol{\lambda}(t)$ between discrete events, rate-independent terms group into $P_g^{\mathrm{fix}}(t)$ and rate slopes into $\beta_{gj}(t)$. 
The support term $\Pi_g$ accounts for the power required to keep GPU active and to coordinate computation and data transfer. For example, a communication task waiting for data can continue polling and draw power above the idle even while no data are transferred. Within each execution state, the model treats support power as affine in the sharing factors. The board power cap~\eqref{eq:dyn-power} thus takes the same normalized linear form as~\eqref{eq:dyn-resource}, with fixed power fraction $r_{P,g}(t)=P_g^{\mathrm{fix}}(t)/P_{\max,g}$ and loading coefficient $A_{P,gj}(t)=\beta_{gj}(t)/P_{\max,g}$.

% To compare simulated waveforms against board telemetry, each onboard sensor samples $P_g(t)$ with effective delay $D_g$ and clock offset $\delta_g$. At query time $t_{gn}^{\mathrm{qry}}$, the sensor reports the latest refresh satisfying time $t_{g\ell}^{\mathrm{ref}}+D_g\leq t_{gn}^{\mathrm{qry}}$, where the held reading $\widehat{y}_{gn}$ averages $P_g(t)$ over an aperture $\tau_g>0$ ending at $t_{g\ell}^{\mathrm{ref}}+\delta_g$.

For grid-level EMT studies, the aggregated computing-load command is $P_{\mathrm{cmd}}(t)=\alpha\sum_g P_g(t)$, where $\alpha$ scales the GPU cluster under synchronous replication.

\section{Validation of Two Real-World AI Training Power Consumption Datasets}
\subsection{Detailed Validation on NYU HPC Power Traces}

AI training experiments were conducted at the NYU High Performance Computing (HPC) facility using four NVIDIA H200 GPUs to train Llama-2 models under four configurations: 7B and 13B models, each with four GPUs located either on one computing node or across four nodes. The objective is to demonstrate the generalizability of the proposed model across different AI model sizes and computing node configurations. For comparison, a \textbf{baseline method} scales the measured power profile of the single-node 7B case along the time axis in proportion to the computational workload, measured in FLOPs. The proposed model uses shared parameters calibrated across configurations.

\begin{table}[!t]
\caption{Modeling Accuracy of Aggregate GPU Power Dynamics}
\vspace{-6pt}
\label{tab:errors}
\centering\footnotesize
\setlength{\tabcolsep}{1.0pt}
\begin{tabular*}{\columnwidth}{@{\extracolsep{\fill}}lrrrr@{}}
\toprule
Target & $T$ (s) & Mean (W) & Swing (W) & Peak (W)\\
\midrule
7B, 4 nodes & 8.62 & 1944 & 157 & 2071\\
\enspace Baseline & 7.61\,(\ensuremath{-}11.7\%) & 2231\,(+14.8\%) & 633\,(+302.7\%) & 2686\,(+29.7\%)\\
\enspace Proposed & \textbf{8.95\,(+3.7\%)} & \textbf{1941\,(\ensuremath{-}0.1\%)} & \textbf{292\,(+86.0\%)} & \textbf{2085\,(+0.7\%)}\\
\midrule
13B, 1 node & 14.41 & 2262 & 746 & 2748\\
\enspace Baseline & 14.70\,(+2.0\%) & 2244\,(\ensuremath{-}0.8\%) & 631\,(\ensuremath{-}15.5\%) & 2694\,(\ensuremath{-}2.0\%)\\
\enspace Proposed & \textbf{14.34\,(\ensuremath{-}0.5\%)} & \textbf{2252\,(\ensuremath{-}0.4\%)} & \textbf{698\,(\ensuremath{-}6.5\%)} & 2687\,(\ensuremath{-}2.2\%)\\
\midrule
13B, 4 nodes & 15.92 & 1959 & 286 & 2173\\
\enspace Baseline & 14.70\,(\ensuremath{-}7.7\%) & 2232\,(+13.9\%) & 634\,(+121.4\%) & 2697\,(+24.1\%)\\
\enspace Proposed & \textbf{16.23\,(+2.0\%)} & \textbf{1991\,(+1.6\%)} & \textbf{320\,(+11.7\%)} & \textbf{2204\,(+1.4\%)}\\
\bottomrule
\end{tabular*}
\par\smallskip
\parbox{\columnwidth}{\scriptsize\raggedright
Parentheses indicate relative errors. All power metrics are based on the aggregate power of four GPUs. Swing is defined as $P_{90}-P_{10}$, and peak as the maximum 200-ms moving average.
}
\vspace{-3mm}
\end{table}

\begin{table}[!t]
\caption{Impact of GPU Resource Sharing on Modeling Accuracy}
\vspace{-6pt}
\label{tab:ablation}
\centering\footnotesize
\setlength{\tabcolsep}{1.2pt}
\begin{tabular*}{\columnwidth}{@{\extracolsep{\fill}}lrrrr@{}}
\toprule
& \multicolumn{2}{c}{7B} & \multicolumn{2}{c}{13B}\\
\cmidrule(lr){2-3}\cmidrule(l){4-5}
& Period (s) & Energy (J) & Period (s) & Energy (J)\\
\midrule
Measured & 8.62 & 4196 & 15.92 & 7818\\
Off ($\eta=0$) & 9.07\,(+5.14\%) & 4355\,(+3.80\%) & 16.43\,(+3.21\%) & 8122\,(+3.90\%)\\
Proposed & \textbf{8.95\,(+3.74\%)} & \textbf{4330\,(+3.19\%)} & \textbf{16.23\,(+1.93\%)} & \textbf{8084\,(+3.41\%)}\\
\bottomrule
\end{tabular*}
\par\smallskip
\parbox{\columnwidth}{\scriptsize\raggedright
Proposed uses $\eta=0.246$. Values average four per-GPU update medians. Energy is per GPU at telemetry bandwidth. Parentheses give signed errors against telemetry.}
\vspace{-3mm}
\end{table}

\begin{figure}[!t]
\centering
\includegraphics[width=0.95\columnwidth]{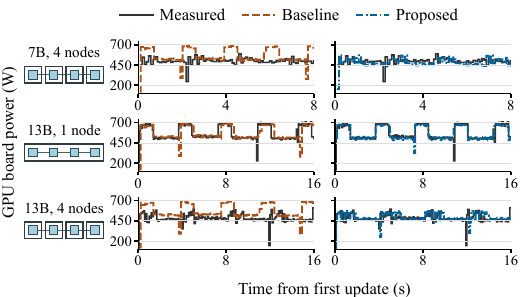}
\vspace{-3mm}
\caption{Measured and modeled NYU HPC GPU power profiles under different AI model sizes and computing node configurations.
}
\label{fig:wave}
\vspace{-3mm}
\end{figure}

As shown in Fig.~\ref{fig:wave}, simple time scaling reasonably approximates the power profile when only the AI model size changes but fails to capture the changes in power consumption dynamics caused by distributing GPUs across multiple nodes. In contrast, the proposed model captures both effects by explicitly modeling computation and communication dynamics. For multi-node training, it reduces the errors in mean and peak aggregate power, while substantially improving the estimation of fluctuation magnitude and period (Table~\ref{tab:errors}). These results demonstrate the model's capability of representing power consumption dynamics across diverse training configurations, which cannot be achieved through simple workload scaling.

Table~\ref{tab:ablation} further shows how resource sharing during concurrent computation and communication affects model accuracy. Reallocating otherwise unused GPU resources improves the estimation of both training iteration and energy consumption.

To demonstrate the model's applicability to grid studies, we scale the modeled and measured aggregate GPU power profiles by the same factor to a 70-MW base and use each as the input to a separate run of the ERCOT AIDC EMT model in PSCAD~\cite{ercot}.
As shown in Fig.~\ref{fig:scale}(a), the proposed model accurately reproduces the grid-side power fluctuations obtained using measured GPU power profiles, with a normalized root mean squared error (NRMSE) of 3.69\%.

\subsection{Larger-Scale Validation with NLR AIDC Dataset}

\begin{figure}[!t]
\centering
\includegraphics[width=0.95\columnwidth]{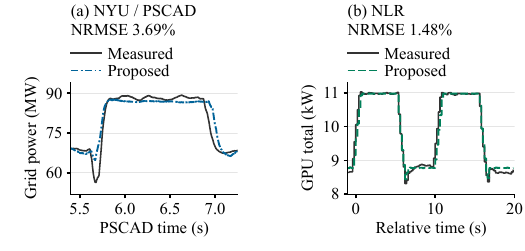}
\vspace{-5mm}
\caption{(a) Grid-side active power simulated in PSCAD using measured and modeled NYU load profiles. (b) Measured and modeled aggregate board power for 16 GPUs at NLR. NRMSE is the waveform RMSE divided by the mean reference power.}
\label{fig:scale}
\vspace{-3mm}
\end{figure}

To further demonstrate its adaptability to different AI models, hardware, and computing scales, we apply the proposed model to a 70B workload on 16 H100 GPUs across four computing nodes in the National Laboratory of the Rockies (NLR) dataset~\cite{nlr}. The same governing equations as in the NYU experiments are used with job-specific parameter calibration.
As shown in Fig.~\ref{fig:scale}(b), the proposed model accurately captures the magnitude, duration, and recurrence of aggregate power fluctuations, yielding an NRMSE of 1.48\%. These results demonstrate the applicability of the proposed model to substantially different and larger computing environments without reformulating the underlying dynamic model.

\section{Conclusion}

This letter addresses a critical gap in AIDC workload modeling for time-domain power system simulations by explicitly capturing the computational origins of power fluctuations. Validation against real-world measurements demonstrates that simple scaling of a reference GPU power profile (i.e., the baseline method) cannot accurately represent AIDC compute loads at scale, while our proposed model can adapt to different AI model sizes, GPU types, and computing node configurations. Integration with existing electrical dynamic models enables time-domain simulations and grid impact studies of AIDCs.

\bibliographystyle{IEEEtran}
\bibliography{reference}

\end{document}